\documentclass[twocolumn]{aastex631}
\usepackage{amsmath}
\usepackage{bm}
\usepackage{verbatim}

\shorttitle{The SpecCLIP Gaia DR4 Catalog II: Stellar Distance Estimates}
\shortauthors{Deng et al.}

\begin{document}

\title{The SpecCLIP Gaia DR4 Catalog II: Stellar Distance Estimates from Gaia DR4 Parallaxes with SpecCLIP-informed Priors}

\correspondingauthor{Yang Huang}
\email{huangyang@ucas.ac.cn}

\author[0009-0008-5286-1060]{Shunhong Deng}
\affiliation{School of Astronomy and Space Science, University of Chinese Academy of Sciences, Beijing 101408, People's Republic of China}

\author[0000-0003-3250-2876]{Yang Huang}
\affiliation{School of Astronomy and Space Science, University of Chinese Academy of Sciences, Beijing 101408, People's Republic of China}
\affiliation{National Astronomical Observatories, Chinese Academy of Sciences, Beijing 100101, People's Republic of China}

\author[0009-0007-5610-6495]{Hongrui Gu}
\affiliation{School of Astronomy and Space Science, University of Chinese Academy of Sciences, Beijing 101408, People's Republic of China}
\affiliation{National Astronomical Observatories, Chinese Academy of Sciences, Beijing 100101, People's Republic of China}

\author[0009-0008-7479-0742]{Bowen Zhang}
\affiliation{School of Astronomy and Space Science, University of Chinese Academy of Sciences, Beijing 101408, People's Republic of China}
\affiliation{National Astronomical Observatories, Chinese Academy of Sciences, Beijing 100101, People's Republic of China}

\author[0009-0002-4542-8046]{Haozhu Fu}
\affiliation{Department of Astronomy, School of Physics, Peking University, Beijing 100871, People's Republic of China}
\affiliation{Kavli Institute for Astronomy and Astrophysics, Peking University, Beijing 100871, People's Republic of China}

\author[0009-0002-6876-4851]{Qikang Feng}
\affiliation{Department of Astronomy, School of Physics, Peking University, Beijing 100871, People's Republic of China}
\affiliation{Kavli Institute for Astronomy and Astrophysics, Peking University, Beijing 100871, People's Republic of China}

\author[0009-0006-7556-8401]{Chuanjie Zheng}
\affiliation{School of Astronomy and Space Science, University of Chinese Academy of Sciences, Beijing 101408, People's Republic of China}

\author[0000-0002-9796-1507]{Shenglan Sun}
\affiliation{Department of Astronomy, School of Physics, Peking University, Beijing 100871, People's Republic of China}
\affiliation{Kavli Institute for Astronomy and Astrophysics, Peking University, Beijing 100871, People's Republic of China}

\author[0000-0002-8328-1447]{Xiaosheng Zhao}
\affiliation{William H. Miller III Department of Physics \& Astronomy, The Johns Hopkins University, Baltimore, MD 21218, USA}

\author[0000-0003-4573-6233]{Timothy C. Beers}
\affiliation{Department of Physics and Astronomy, University of Notre Dame, Notre Dame, IN 46556, USA} 
\affiliation{Joint Institute for Nuclear Astrophysics—Center for the Evolution of the Elements (JINA-CEE), USA}

\begin{abstract}
We present improved parallax-based distances for stars with stellar parameters derived from \textit{Gaia} DR4 XP spectra using SpecCLIP.
We infer Bayesian distances for 1.37 billion stars using two approaches: a flat distance prior and population-dependent three-dimensional (3D) Galactic spatial priors informed by XP-based chemical abundances.
Our final sample comprises 364,026,465 stars with mean XP spectral signal-to-noise ratios above 10 and satisfying distance and astrometric quality criteria, enabling joint analyses with their XP-based stellar parameters.
For 58\% of this sample, the two distance estimates agree within 5\%, indicating little sensitivity to the adopted prior.
For a further $\sim18\%$, the estimates differ by at least 5\% despite positive parallaxes with relative uncertainties below 30\%, highlighting the importance of spatial priors.
The remaining $\sim24\%$ have less precise or negative parallaxes, with distances that are strongly dependent on the adopted prior.
Comparisons with independent photometric distances to primary red clump and RR Lyrae stars show that, for relative parallax uncertainties of 20--30\%, the 3D spatial priors substantially reduce systematic distance offsets and yield 36--56\% and 13--22\% smaller distance scatters, respectively, than the flat prior. Tests using members of two open clusters and two globular clusters further demonstrate improved internal consistency, with reductions in distance scatter of 5--21\% for the three more distant clusters. Based on these results, we recommend the 3D distances for our final sample. This distance catalog extends the scientific utility of SpecCLIP for Galactic studies.
\end{abstract}


\section{Introduction}
\label{Sect.1}

\par Accurate stellar distances are fundamental to determining the intrinsic properties of stars and understanding the structure, dynamics, and evolution of the Milky Way \citep{RixBovy2013}. The \textit{Gaia} mission \citep{Gaia2016} has transformed stellar distance measurements by providing trigonometric parallaxes for more than a billion stars, with progressively improved astrometric precision across successive data releases \citep{Gaia2018,Gaia2021}. With the further improvement in astrometric precision, the fourth \textit{Gaia} data release (DR4; \citealt{Creevey2026}) extends the volume of the Milky Way over which reliable parallax-based stellar distances can be determined.

\par For stars with precise parallaxes, reliable distances can be obtained by directly inverting the parallaxes after correcting for systematic offsets. As parallax precision decreases, Bayesian inference becomes increasingly important, and the resulting distance estimates become more sensitive to the adopted prior \citep[][as illustrated in Fig.~\ref{fig:population_posteriors}]{BailerJones2015,Astraatmadja2016,Luri2018,BailerJones2018}. Using \textit{Gaia} Early Data Release 3 (EDR3; \citealt{Gaia2021}), \citet{BailerJones2021} derived geometric distances for approximately 1.47 billion sources using direction-dependent distance priors and photogeometric distances for 1.35 billion sources by incorporating additional photometric information. Stellar parameters inferred from spectroscopic observations have also been widely used to provide complementary constraints on stellar distances \citep{Anders2019,LeungBovy2019,Anders2022}. With the improved parallax precision of \textit{Gaia} DR4, it is particularly timely to reassess the distance range over which direct parallax inversion remains reliable, quantify the fraction of stars whose distance estimates are largely insensitive to the adopted prior, and establish the regimes in which the choice of prior becomes increasingly important and eventually dominates the distance inference over the parallax measurements.

\par The Galactic thin disk, thick disk, and halo exhibit distinct distributions in both chemical abundance and spatial coordinates \citep{Juric2008,Carollo2010,RixBovy2013,Hayden2015}. Recent studies \citep{Andrae2023,Zhang2023}, including the first paper of the \textit{SpecCLIP Gaia DR4 Catalog} series (Gu et al. 2026, submitted, hereafter Paper~I), have demonstrated that stellar metallicities ([Fe/H]) and $\alpha$-element abundances ([$\alpha$/Fe]) inferred from \textit{Gaia} XP spectra can be used to distinguish these stellar populations. For stars with reliable chemical abundance estimates from XP spectra, we can therefore use their locations in the [Fe/H]--[$\alpha$/Fe] plane to identify their likely population membership and construct corresponding spatial priors. Incorporating these chemistry-informed spatial priors into a Bayesian framework enables us to better constrain stellar distances from \textit{Gaia} DR4 parallaxes, particularly for stars with relatively large parallax uncertainties.

\par In this second paper of the \textit{SpecCLIP Gaia DR4 Catalog} series, we derive Bayesian stellar distances from \textit{Gaia} DR4 parallaxes using a flat distance prior and chemistry-informed, population-dependent three-dimensional (3D) Galactic spatial priors. By comparing the two Bayesian distance estimates with direct parallax inversion and validating them against independent distance tracers and star clusters, we identify three regimes: where distances are well constrained by parallaxes and largely insensitive to the prior, where the prior becomes important, and where the distance inference is predominantly governed by the prior owing to very large parallax uncertainties. The resulting distance catalog also provides the basis for estimating stellar ages, masses, and radii in Paper~III (Feng et al. 2026, submitted) and constructing a three-dimensional dust reddening map of the Milky Way in Paper~V (Zhang et al. 2026, submitted).

\par This paper is organized as follows.
Section~\ref{Sect.2} describes the data and sample selection.
Section~\ref{Sect.3} presents the distance estimation methods.
Section~\ref{Sect.4} examines the effects of the adopted priors and validates the distance estimates.
Section~\ref{Sect.5} describes the distance catalog and provides recommendations for its use.
Finally, Section~\ref{Sect.6} summarizes our results.

\section{Data and Sample Selection}
\label{Sect.2}
\subsection{Basic Data}
\label{Sect.2.1}

\par SpecCLIP \citep{Zhao2026} is a foundation model for stellar spectroscopy that uses contrastive learning to align \textit{Gaia} XP and LAMOST low-resolution spectra in a shared representation space, enabling stellar labels to be inferred from XP spectra alone. In Paper~I, SpecCLIP is applied to \textit{Gaia} DR4 XP spectra to derive stellar atmospheric parameters, chemical abundances, interstellar reddening, and asteroseismic quantities for giant candidates.

\par To ensure reliable stellar parameters and chemical abundances, we select 390,687,276 stars with mean XP spectral S/N (\texttt{xp\_snr\_mean}) greater than 10, defined in Paper~I as the average of the median S/N values over the wavelength ranges of 400--630 and 650--900~nm. For these stars, we combine \textit{Gaia} DR4 astrometric measurements \citep{Creevey2026} with SpecCLIP estimates of $[\mathrm{Fe/H}]$ and $[\alpha/\mathrm{Fe}]$ to infer stellar distances.

\begin{deluxetable}{lrr}
\tablecaption{Summary of the SpecCLIP distance catalog.}
\label{tab:catalogue_summary}
\setlength{\tabcolsep}{4pt}
\tabletypesize{\scriptsize}
\tablehead{
\colhead{Sample} &
\colhead{Number} &
\colhead{Fraction (\%)}
}
\startdata
\multicolumn{3}{l}{\textit{Catalog construction}} \\
Stellar sources (\texttt{xp\_snr\_mean} $>10$)
    & 390,687,276 & 100.00 \\
Sources with parallaxes (after NSS recovery)
    & 390,686,253 & 99.9997 \\
\hline
\multicolumn{3}{l}{\textit{Recovered NSS astrometry}} \\
\texttt{JerkColour}
    & 2,975,275 & 0.7615 \\
\texttt{OrbitalPoorlyConstrained}
    & 538,466 & 0.1378 \\
\texttt{AstroSpectroSB2}
    & 1,108 & 0.0003 \\
Total recovered sources
    & 3,514,849 & 0.8997 \\
\hline
\multicolumn{3}{l}{\textit{Distance estimates}} \\
Inverse parallax
    & 371,829,414 & 95.17 \\
Flat Bayesian
    & 379,131,156 & 97.04 \\
3D Bayesian
    & 379,131,156 & 97.04 \\
\hline
\multicolumn{3}{l}{\textit{Distance quality}} \\
Successful estimates (flag 0)
    & 364,566,039 & 93.31 \\
Estimates with boundary warnings (flag 1)
    & 14,565,117 & 3.73 \\
No 3D estimate (flag 2)
    & 11,556,120 & 2.96 \\
\hline
\multicolumn{3}{l}{\textit{Recommended distance sample}} \\
Low-$\alpha$ disk
    & 297,700,025 & 76.20 \\
High-$\alpha$ disk
    & 49,762,902 & 12.74 \\
Halo
    & 16,563,538 & 4.24 \\
Total recommended sources
    & 364,026,465 & 93.18 \\
\enddata
\tablecomments{
All fractions are calculated relative to the sample of
390,687,276 stellar sources with
\texttt{xp\_snr\_mean} $>10$.
Sources with parallaxes include those with astrometry
recovered from the NSS tables.
The flags in the distance quality section refer to
\texttt{d\_3d\_flag}.
The recommended sample is further restricted to sources with \texttt{d\_3d\_flag} $=0$ (finite and positive 3D distances) and \texttt{flag\_astrometry} $=0$ or $1$.
}
\end{deluxetable}

\begin{figure*}[!t]
\centering
\includegraphics[width=\textwidth]{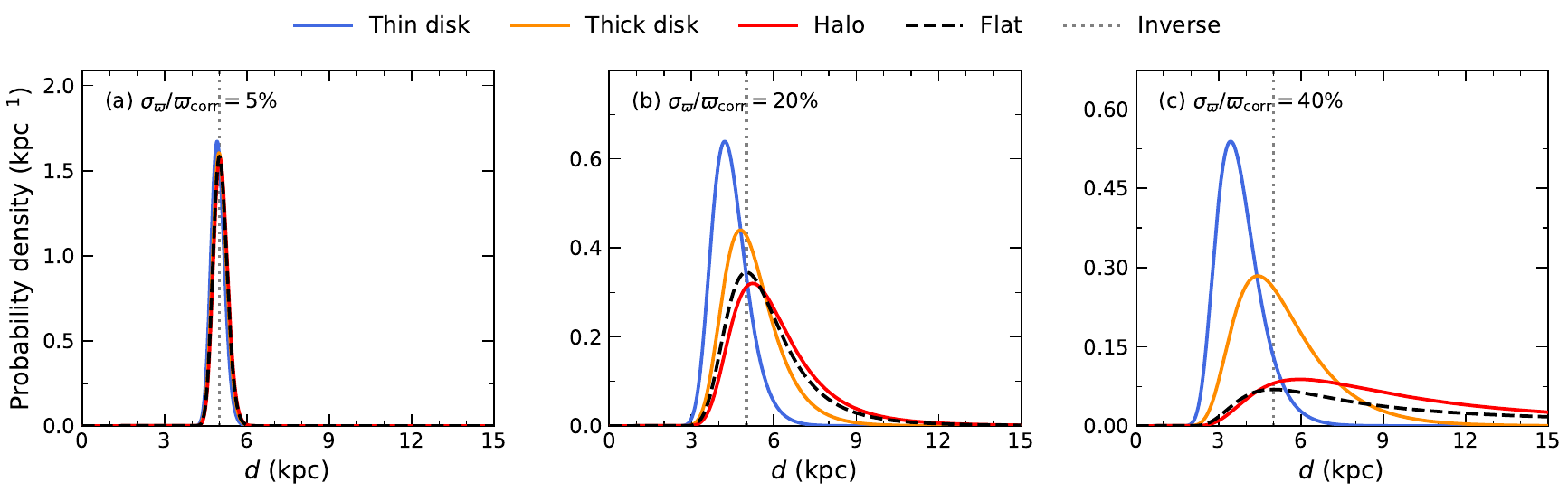}
\caption{Illustration of the effect of parallax precision on stellar distance estimates. The three panels show the prior-insensitive, prior-sensitive, and strongly prior-dependent regimes, represented by relative parallax uncertainties of 5\%, 20\%, and 40\%, respectively. The parallax is fixed at 0.2 mas, with Galactic coordinates of $(l,b)=(90^\circ,30^\circ)$.}
\label{fig:population_posteriors}
\end{figure*}

\subsection{Supplementary Astrometry for Non-single Stars}
\label{Sect.2.2}
\par Parallaxes and proper motions are missing from the main \textit{Gaia} DR4 \texttt{gaia\_source} table for 3,527,560 stars in Paper~I with non-single-star (NSS) solutions (\texttt{astrometric\_params} = 2015 or 2079) due to a known issue in \textit{Gaia} DR4\footnote{\url{https://gea.esac.esa.int/archive/documentation/GDR4/Catalogue_consolidation/chap_cu9cva/sec_cu9cva_coin/ssec_cu9cva_coin_issues.html}}.
We recover these measurements and their associated uncertainties from the \textit{Gaia} DR4 \texttt{nss\_acceleration\_astro} and \texttt{nss\_two\_body\_orbit} tables \citep{Arenou2026} by matching \textit{Gaia} \texttt{source\_id}.
The recovered solutions comprise 2,987,025 \texttt{JerkColour}, 539,427 \texttt{OrbitalPoorlyConstrained}, and 1,108 \texttt{AstroSpectroSB2} solutions.
Among these stars, 3,514,849 have \texttt{xp\_snr\_mean} above 10 (Table~\ref{tab:catalogue_summary}).
We use \texttt{flag\_astrometry} to distinguish the different types of astrometric solutions (Table~\ref{tab:distance_fields}).

\begin{deluxetable*}{llrl}
\tablecaption{Samples used for distance validation.}
\label{tab:validation_samples}
\tabletypesize{\footnotesize}
\tablehead{
\colhead{Sample} &
\colhead{Reference} &
\colhead{Sample Size} &
\colhead{Reference Distance}
}
\startdata
Primary red clump stars & \citet{Huang2020} & 71,724 & Photometric distance \\
RR Lyrae stars & \citet{Li2023} & 27,387 & Photometric distance \\
Open clusters (two) & \citet{Hunt2024} & 3,517 & Literature cluster distance \\
Globular clusters (two) & \citet{Vasiliev2021} & 10,269 & Literature cluster distance \\
\enddata
\tablecomments{The sample sizes are given after the quality selection described in Section~\ref{Sect.2.3}.}
\end{deluxetable*}

\subsection{Comparison Data}
\label{Sect.2.3}

\par To assess the performance and applicability of our distance estimates at different levels of parallax precision, we compare distances inferred using different priors with independent photometric distances to primary red clump stars (PRCs) and RR Lyrae stars (RRLs), which predominantly trace the Galactic disk and halo populations, respectively. We further assess the internal consistency of our distance estimates using members of open clusters (OCs) and globular clusters (GCs).
These validation samples are drawn from our recommended sample of 364,026,465 stars with \texttt{xp\_snr\_mean} $>10$, \texttt{d\_3d\_flag} $=0$ (finite and positive 3D distances), and \texttt{flag\_astrometry} $=0$ or $1$.
For all three methods (direct parallax inversion and Bayesian inference with either a flat distance prior or 3D spatial priors), we further require $0<\mathrm{RUWE}<1.4$ and $0<\sigma_\varpi/\varpi_{\rm corr}<0.3$, where RUWE is the renormalized unit weight error and $\sigma_\varpi/\varpi_{\rm corr}$ is the relative parallax uncertainty based on the zero-point-corrected parallax (Section~\ref{Sect.3.1}).

\par The PRC sample, representing predominantly the Galactic disk population, is taken from \citet{Huang2020}, who derive photometric distances based on the $K_s$-band absolute magnitudes of PRCs, with typical distance uncertainties of 5--10\%. Following \citet{Huang2021}, we select stars with LAMOST spectral S/N $>50$, photometric distances greater than 0.85~kpc, ages between 2 and 14~Gyr, and $K_s$-band photometric uncertainties smaller than 0.03~mag. As tracers of the Galactic halo population, we adopt the RRL sample of \citet{Li2023} and select RRab and RRc stars with consistent pulsation classifications between \citet{Li2023} and \textit{Gaia} DR4 \citep{Clementini2026}. For both samples, we require relative photometric distance uncertainties below 20\%.

\par Star clusters provide an independent test of the internal consistency of our distance estimates, as their members are expected to lie at nearly the same distance.
We adopt OCs and GCs as representative tracers of the Galactic disk and halo populations, respectively. The membership catalogs are taken from \citet{Hunt2024} for OCs and \citet{Vasiliev2021} for GCs, while the reference distances are adopted from \citet{Hunt2024} and \citet{Baumgardt2021}, respectively.
For OCs, we require \texttt{cluster\_kind} $=$ \texttt{o}, \texttt{cluster\_cst} $>5$, \texttt{cluster\_class\_50} $>0.5$, and membership probabilities greater than 0.5. For GCs, we require membership probabilities greater than 0.9. We select two relatively distant OCs (NGC~7789 and NGC~6791) and two GCs (NGC~5139 and NGC~2808), each containing at least 100 members satisfying our quality criteria. These clusters are particularly useful for assessing the impact of spatial priors on distance inference as parallax precision decreases. Table~\ref{tab:validation_samples} summarizes the four validation samples.


\begin{figure*}[!t]
\centering
\includegraphics[width=\textwidth]{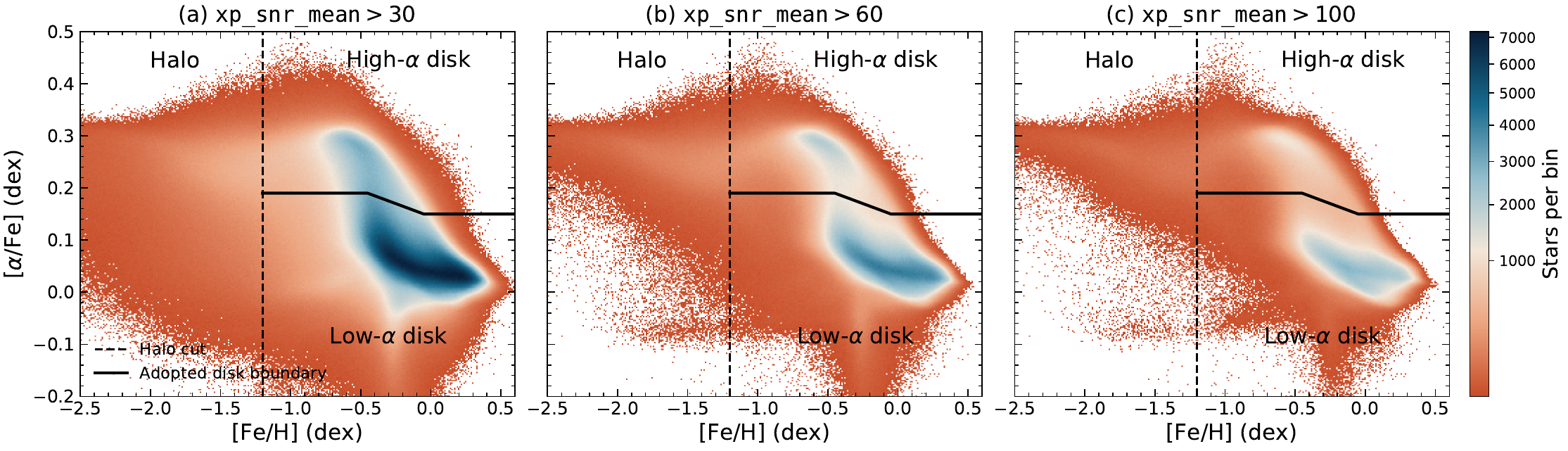}
\caption{Distribution of giant stars ($\log g<3$) in the \({\rm [Fe/H]}\)--$[\alpha/{\rm Fe}]$ plane for \texttt{xp\_snr\_mean} greater than 30, 60, and 100, respectively. The dashed and solid lines mark the adopted halo cut and the boundary between the low- and high-$\alpha$ disk populations, respectively. The color scale indicates the number of stars per bin.}
\label{fig:chemical_classification}
\end{figure*}

\section{Distance Estimation}
\label{Sect.3}
\subsection{Bayesian Distance Estimation}
\label{Sect.3.1}

\par Before estimating stellar distances, we correct the \textit{Gaia} DR4 parallaxes for the systematic bias using \texttt{tentative\_parallax\_bias} \citep{Lindegren2026},
\begin{equation}
    \varpi_{\rm corr} = \varpi - \varpi_{\rm zp},
\end{equation}
where $\varpi$ is the observed parallax and $\varpi_{\rm zp}$ is the \texttt{tentative\_parallax\_bias}.
Throughout this section, distances are expressed in kpc and parallaxes in mas.
We adopt the parallax uncertainties as reported in \textit{Gaia} DR4, without applying any additional scaling factors or including the uncertainties associated with the parallax zero-point correction.

\par For stars with positive corrected parallaxes, the inverse-parallax distance and its first-order uncertainty are given by
\begin{equation}
    d_{\rm inv} = \frac{1}{\varpi_{\rm corr}},
    \qquad
    \sigma_{d_{\rm inv}} = \frac{\sigma_\varpi}{\varpi_{\rm corr}^{2}}.
\end{equation}
 The resulting distances (hereafter Inverse) become increasingly unreliable as the relative parallax uncertainty increases and cannot be obtained for stars with negative parallaxes.

\par As illustrated in Figure~\ref{fig:population_posteriors}, the inferred distances become increasingly sensitive to the adopted prior as parallax precision decreases.
We estimate stellar distances within a Bayesian framework, in which the posterior probability density of the distance $d$ is given by
\begin{equation}
    P(d\mid\varpi_{\rm corr},\sigma_\varpi)
    \propto
    P(\varpi_{\rm corr}\mid d,\sigma_\varpi)P(d),
\end{equation}
where $P(d)$ is the distance prior.
Assuming Gaussian uncertainties in the parallax measurements, the likelihood is given by
\begin{equation}
    P(\varpi_{\rm corr}\mid d,\sigma_\varpi)
    =
    \frac{1}{\sqrt{2\pi}\sigma_\varpi}
    \exp\left[
    -\frac{(\varpi_{\rm corr}-1/d)^2}{2\sigma_\varpi^2}
    \right].
\end{equation}

\par In this work, we consider two types of priors: a flat distance prior and population-dependent 3D Galactic spatial priors informed by stellar chemical abundances.
The flat distance prior is defined as
\begin{equation}
    P(d)=
    \begin{cases}
        \displaystyle\frac{1}{d_{\rm max}-d_{\rm min}},
        & d_{\rm min}\leq d\leq d_{\rm max},\\
        0, & \mathrm{otherwise},
    \end{cases}
\end{equation}
where $d_{\rm min}=10^{-5}$ kpc and $d_{\rm max}=100$ kpc are the lower and upper limits of the distance grid, respectively.
Within this interval, the posterior probability density is proportional to the parallax likelihood.
The resulting distances (hereafter Flat) serve as a comparison for examining the effects of the 3D spatial priors described in Section~\ref{Sect.3.2}.
For stars with poorly constrained parallaxes, the Flat distances may depend strongly on the adopted upper distance limit.

\par   

\begin{figure*}[!t]
\centering
\includegraphics[width=1\textwidth]{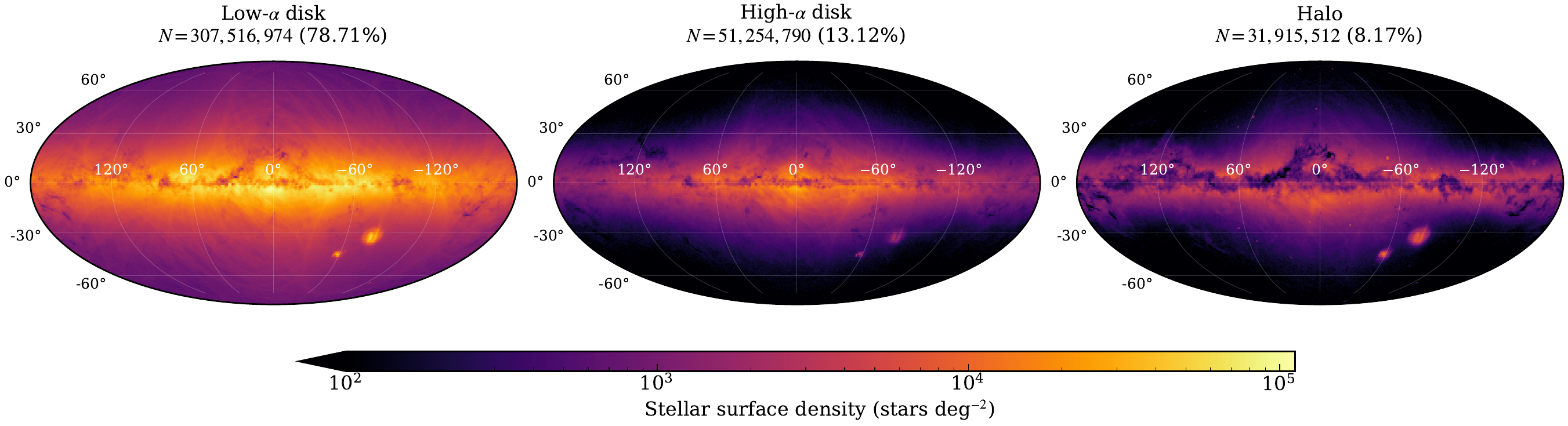}
\caption{All-sky stellar density distributions in Galactic coordinates for the low-$\alpha$ disk (left), high-$\alpha$ disk (middle), and halo (right) populations. The color coding indicates the stellar surface density in units of stars~deg$^{-2}$. The total number of stars and their fraction of the full sample are indicated above each panel. The whole sample presented here comprises 390,687,276 stars with \texttt{xp\_snr\_mean} $>10$.}
\label{fig:spatial_distributions}
\end{figure*}

\begin{figure*}[!t]
\centering
\includegraphics[width=\textwidth]{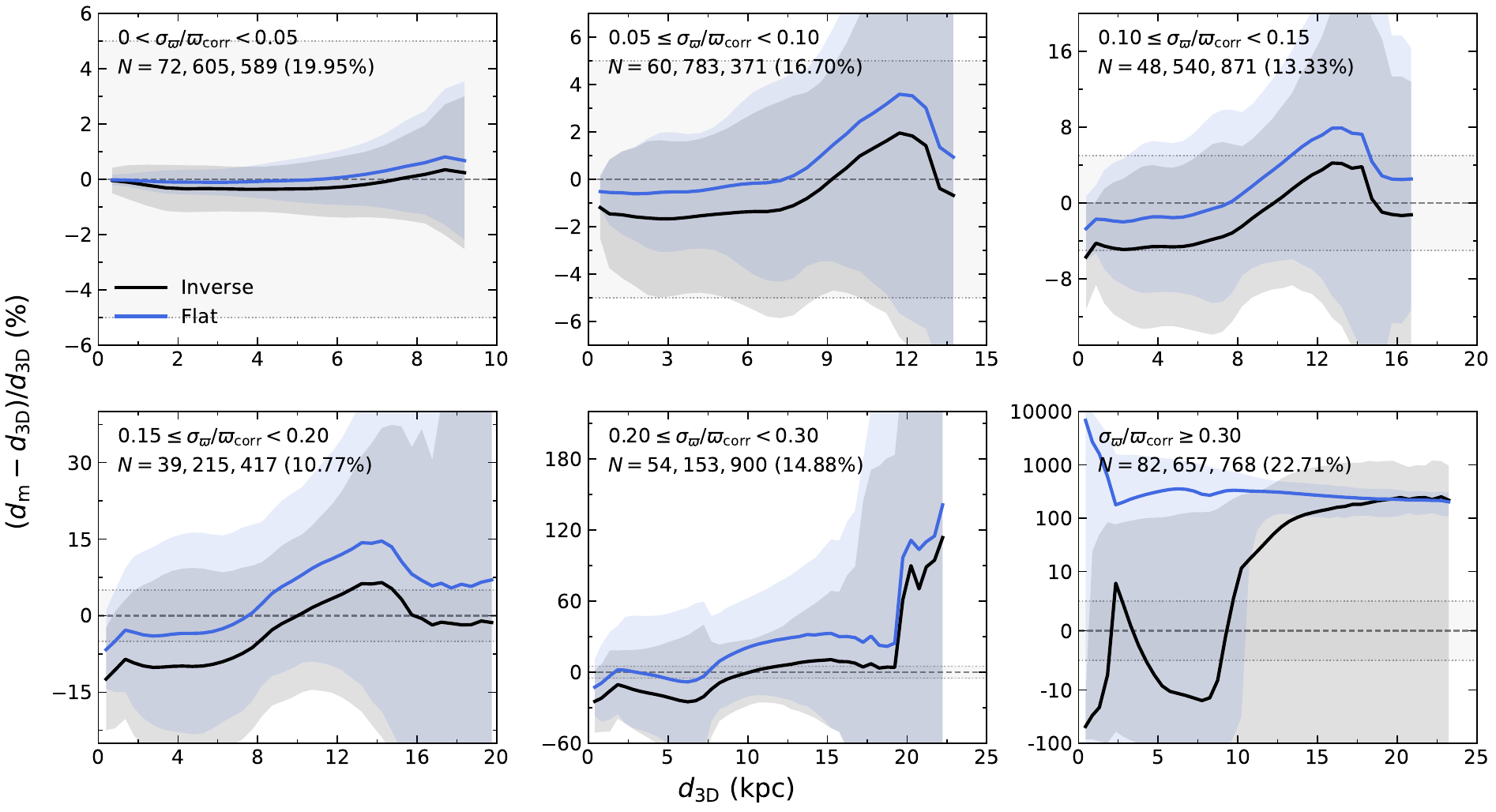}
\caption{Relative differences of the Inverse (black) and Flat (blue) distances with respect to the 3D distances as a function of $d_{\rm 3D}$ in six intervals of relative parallax uncertainty.
The solid curves indicate the medians, and the shaded regions represent $\pm3\sigma$ around the medians, where $\sigma=(P_{84}-P_{16})/2$ is the robust dispersion in each distance bin.
The horizontal dashed and dotted lines indicate zero and $\pm5\%$, respectively.
The number of stars and the corresponding fraction of the full recommended sample are given in each panel.
Stars with negative corrected parallaxes are not shown.
}
\label{fig:distance_comparison}
\end{figure*}


\begin{deluxetable*}{lcccccccc}
\tablecaption{Relative Differences between the 3D and Flat Distances at Different Parallax Precisions
\label{tab:distance_difference}}
\tablewidth{0pt}
\tabletypesize{\small}
\tablehead{
\colhead{} &
\multicolumn{6}{c}{$\sigma_\varpi/\varpi_{\rm corr}$} &
\colhead{} &
\colhead{} \\
\cline{2-7}
\colhead{$\Delta_{\rm Diff}$} &
\colhead{$0$--$5\%$} &
\colhead{$5$--$10\%$} &
\colhead{$10$--$15\%$} &
\colhead{$15$--$20\%$} &
\colhead{$20$--$30\%$} &
\colhead{$\geq30\%$} &
\colhead{$\varpi_{\rm corr}<0$} &
\colhead{Total}
}
\startdata
$0$--$5\%$
& 72,605,579
& 60,724,424
& 43,967,761
& 20,008,157
& 12,877,984
& 1,084,312
& 0
& 211,268,217 \\
& (100.00\%)
& (99.90\%)
& (90.58\%)
& (51.02\%)
& (23.78\%)
& (1.31\%)
& (0.00\%)
& (58.04\%) \\
\noalign{\smallskip}
$5$--$10\%$
& 10
& 56,229
& 4,301,812
& 13,181,419
& 12,051,519
& 1,093,780
& 0
& 30,684,769 \\
& ($<0.01\%$)
& (0.09\%)
& (8.86\%)
& (33.61\%)
& (22.25\%)
& (1.32\%)
& (0.00\%)
& (8.43\%) \\
\noalign{\smallskip}
$\geq10\%$
& 0
& 2,718
& 271,298
& 6,025,841
& 29,224,397
& 80,479,676
& 6,069,549
& 122,073,479 \\
& (0.00\%)
& ($<0.01\%$)
& (0.56\%)
& (15.37\%)
& (53.97\%)
& (97.36\%)
& (100.00\%)
& (33.53\%) \\
\hline
Total
& 72,605,589
& 60,783,371
& 48,540,871
& 39,215,417
& 54,153,900
& 82,657,768
& 6,069,549
& 364,026,465 \\
& (19.95\%)
& (16.70\%)
& (13.33\%)
& (10.77\%)
& (14.88\%)
& (22.71\%)
& (1.67\%)
& (100.00\%) \\
\enddata
\tablecomments{
The relative distance difference in percent is defined as $\Delta_{\rm Diff}=100\times|d_{\rm Flat}-d_{\rm 3D}|/d_{\rm 3D}$. The numbers in parentheses give the corresponding fractions within each column.
All intervals include their lower bounds and exclude their upper bounds.
Stars with negative corrected parallaxes are listed separately.
The fractions in the last row and the last column are calculated with respect to the full recommended sample of 364,026,465 stars. 
}
\end{deluxetable*}

\subsection{Population-dependent Three-dimensional Galactic Spatial Priors}
\label{Sect.3.2}

\par To incorporate stellar chemistry into the distance inference, we follow the approaches of \citet{Navarro2011}, \citet{Hayden2015}, and \citet{Yan2019} to empirically define the boundaries separating the thin-disk, thick-disk, and halo populations in the $[\mathrm{Fe/H}]$--$[\alpha/\mathrm{Fe}]$ plane. Figure~\ref{fig:chemical_classification} shows the chemical abundance distributions of giant stars ($\log g<3$) for three different thresholds of \texttt{xp\_snr\_mean}. We use giants for this illustration because of their more manageable sample size, more precise $[\alpha/\mathrm{Fe}]$ estimates, and larger spatial coverage, which ensures substantial sampling of the halo population and facilitates both the empirical definition and subsequent validation of the population boundaries. The low- and high-$\alpha$ sequences become increasingly distinct toward higher spectral S/N, enabling a clearer separation of the three populations.
We assign stars with ${\rm [Fe/H]}<-1.2$ to the halo population and separate the remaining stars into low- and high-$\alpha$ populations using the following piecewise linear boundary:
\begin{equation}
f(F)=
\begin{cases}
0.19, & F\leq-0.45,\\
0.145-0.1F, & -0.45<F<-0.05,\\
0.15, & F\geq-0.05,
\end{cases}
\label{eq:chemical_boundary}
\end{equation}
where $F={\rm [Fe/H]}$.
Among the remaining stars, those with $[\alpha/{\rm Fe}]<f(F)$ and $[\alpha/{\rm Fe}]\geq f(F)$ are assigned to the low- and high-$\alpha$ populations, respectively.
Although only giant stars are shown in Figure~\ref{fig:chemical_classification}, we apply the same classification to all stars with finite abundance estimates.

\par Figure~\ref{fig:spatial_distributions} shows the all-sky distributions of the three chemically selected populations for stars with \texttt{xp\_snr\_mean} $>10$. The low-$\alpha$ population is strongly concentrated toward the Galactic plane, while the high-$\alpha$ population extends to higher Galactic latitudes. The halo population is more broadly distributed across the sky, with several prominent globular clusters and dwarf galaxies readily identifiable. The Large Magellanic Cloud (LMC) is clearly visible in the low-$\alpha$ and halo populations but is largely absent from the high-$\alpha$ population, consistent with the paucity of high-$\alpha$ stars in the LMC revealed by APOGEE spectroscopy \citep{Hasselquist2021}. Remarkably, these distinct spatial patterns emerge from a classification based solely on XP-derived chemical abundances, without using stellar distances or kinematics, lending support to the adoption of population-dependent spatial priors. We emphasize that the purpose of this chemical classification is to guide the choice of spatial priors rather than to establish definitive population membership for individual stars.

\par Based on the above classification, we adopt the spatial density profiles of the thin disk, thick disk, and stellar halo for the low-$\alpha$, high-$\alpha$, and halo populations, respectively.
For each star, we construct a distance prior from the spatial density profile of its assigned population along the line of sight.
The posterior probability density is then given by
\begin{equation}
P(d|\varpi_{\rm corr},\sigma_\varpi,l,b,k)\propto
P(\varpi_{\rm corr}|d,\sigma_\varpi)d^2\rho_k(R,z),
\label{eq:posterior_3d}
\end{equation}
where $l$ and $b$ are Galactic longitude and latitude, respectively, $k$ denotes the assigned population, and $\rho_k(R,z)$ is its spatial density.

\par Following \citet{McMillan2018}, we adopt double-exponential density profiles for the thin and thick disks and a spherical power-law profile for the stellar halo \citep{Juric2008,Carollo2010},
\begin{equation}
\rho_k(R,z)\propto
\begin{cases}
\exp\left(-\frac{R}{R_1}-\frac{|z|}{z_1}\right), & \mathrm{thin\ disk},\\[4pt]
\exp\left(-\frac{R}{R_2}-\frac{|z|}{z_2}\right), & \mathrm{thick\ disk},\\[4pt]
r_{\rm GC}^{-\alpha}, & \mathrm{halo},
\end{cases}
\label{eq:density}
\end{equation}
where $R$, $z$, and $r_{\rm GC}$ are the Galactocentric cylindrical radius, vertical distance from the Galactic plane, and Galactocentric spherical radius, respectively. We adopt radial scale lengths of $R_1=2.6$ and $R_2=3.6$~kpc and vertical scale heights of $z_1=0.3$ and $z_2=0.9$~kpc for the thin and thick disks, respectively. For the stellar halo, we adopt a power-law index of $\alpha=3.39$ \citep{Carollo2010}. As the adopted power-law density profile diverges toward the Galactic center, we follow the approach of \citet{McMillan2018} and impose an arbitrary inner cutoff at $r_{\rm GC}=3$~kpc, within which the density is held constant at its value at the cutoff radius. The Galactocentric coordinates are calculated as
\begin{align}
R^2&=R_0^2+d^2\cos^2 b-2R_0d\cos b\cos l,\\
z&=z_0+d\sin b,\\
r_{\rm GC}&=\sqrt{R^2+z^2},
\end{align}
where $R_0=8.28$~kpc and $z_0=25$~pc are the adopted solar Galactocentric radius and height above the Galactic plane, respectively \citep{BlandHawthorn2016,GravityCollaboration2024}.

\par We derive distances and their uncertainties from the resulting posterior distributions following the same procedure as for the Flat distances. We hereafter refer to these estimates as the 3D distances. The reported uncertainties are conditional on the adopted spatial priors and do not account for uncertainties in the chemical classification or the parameters of the density profiles.

\section{Distance Comparisons and Validation}
\label{Sect.4}
\subsection{Comparison of Distance Estimates}
\label{Sect.4.1}

\par As shown in Figure~\ref{fig:population_posteriors}, the effects of spatial priors on distance estimates increase with relative parallax uncertainty.
We now quantify these effects using the stellar distances derived in this work.
Of the 364,026,465 stars in our recommended sample, 357,956,916 have valid distance estimates from all three methods (Inverse, Flat, and 3D).
Figure~\ref{fig:distance_comparison} shows the relative differences (in percent) between the Inverse and Flat distances and the 3D distances, defined as
\begin{equation}
\Delta_m=100\times\frac{d_m-d_{\rm 3D}}{d_{\rm 3D}},
\label{eq:internal_residual}
\end{equation}
where $m$ denotes either the Inverse or Flat method. For six intervals of relative parallax uncertainty, defined as $f_\varpi=\sigma_\varpi/\varpi_{\rm corr}$, we show the median of $\Delta_m$ and the corresponding $\pm3\sigma$ intervals as a function of $d_{\rm 3D}$, where $\sigma=(P_{84}-P_{16})/2$.

\par For stars with $0<f_\varpi<0.05$, the median differences are smaller than $1\%$ in absolute value, and the $\pm3\sigma$ intervals around the medians remain within $\pm5\%$ out to approximately 9~kpc. Of the 72,605,589 stars in this interval, 72,605,579 ($>99.9999\%$) have both Inverse and Flat distances within $5\%$ of the 3D distances. In this regime, the distance estimates are largely insensitive to the adopted prior, and direct parallax inversion is generally sufficient. For stars with $0.05\leq f_\varpi<0.10$, the median differences remain small over most of the distance range, although the scatter increases. At $f_\varpi\geq0.10$, systematic differences of several percent or more become apparent, even at distances of only a few kpc. At $f_\varpi\geq0.30$, the Flat distances can substantially exceed the 3D distances, reflecting the increasingly dominant role of the prior as the parallax constraints weaken.

\par To isolate the impact of the 3D spatial priors, we further compare the Flat and 3D distances for all 364,026,465 stars in the recommended sample, including those with negative corrected parallaxes. Table~\ref{tab:distance_difference} summarizes the absolute relative differences between the two distance estimates as a function of parallax precision. For stars with $0<f_\varpi<0.10$, the two estimates agree within $5\%$ for nearly all stars. This fraction decreases to $90.58\%$, $51.02\%$, and $23.78\%$ for $f_\varpi$ in the intervals $0.10$--$0.15$, $0.15$--$0.20$, and $0.20$--$0.30$, respectively. For stars with $f_\varpi\geq0.30$, $97.36\%$ exhibit relative distance differences of at least $10\%$, and this fraction reaches $100\%$ for those with negative corrected parallaxes.

\par Based on these comparisons, we divide the recommended sample into three groups. For 211,268,217 stars ($58.04\%$), the Flat and 3D distances agree within $5\%$, indicating little sensitivity to the choice of prior. For a further 65,115,243 stars ($17.89\%$), the two distance estimates differ by at least $5\%$ despite positive corrected parallaxes with relative uncertainties below $30\%$. In this regime, parallaxes still provide meaningful distance constraints, but incorporating physically motivated spatial priors becomes important. The remaining 87,643,005 stars ($24.08\%$) have either relative parallax uncertainties of at least $30\%$ or negative corrected parallaxes, with relative distance differences of at least $5\%$. Their distance estimates are strongly prior-dependent and should therefore be used with caution.

\par The second group is of particular interest in this work, as its distance estimates stand to benefit from the additional constraints provided by chemistry-informed spatial priors. In the following section, we assess the extent to which the 3D spatial priors improve distance accuracy and precision using independent photometric distances and members of star clusters.

\begin{figure*}[!t]
\centering
\includegraphics[width=1\textwidth]{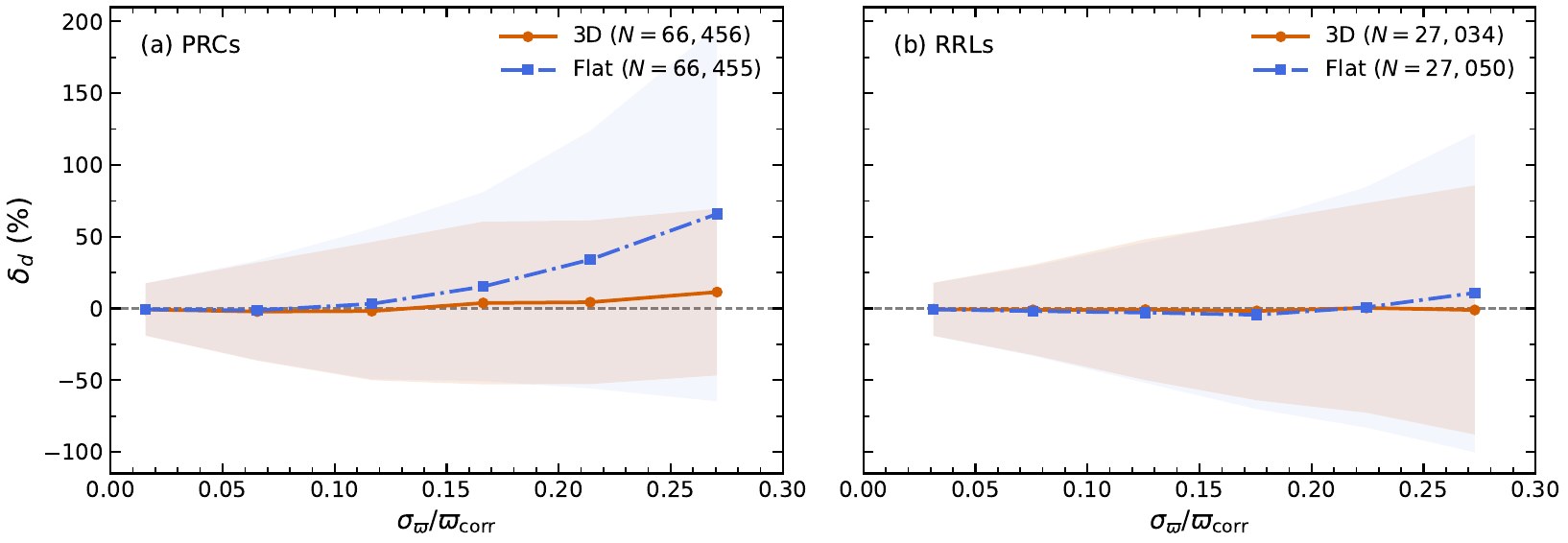}
\caption{Relative distance residuals as a function of relative parallax uncertainty for PRCs (left) and RRLs (right).
The orange solid and blue dash-dotted lines indicate the median residuals for the 3D and Flat distances, respectively.
The shaded regions represent $\pm3\sigma$ around the medians, where $\sigma=(P_{84}-P_{16})/2$ is the robust dispersion of the residuals in each bin.
We adopt a bin width of 5\% and perform iterative $3\sigma$ clipping separately for each method in each bin.
Only bins with at least 20 stars remaining for both methods after clipping are shown.
The sample sizes given in the legends are the numbers of stars retained after clipping in the displayed bins for each method.
The gray dashed lines mark zero residual.
}
\label{fig:distance_validation}
\end{figure*}

\begin{figure*}[!t]
\centering
\includegraphics[width=1\textwidth]{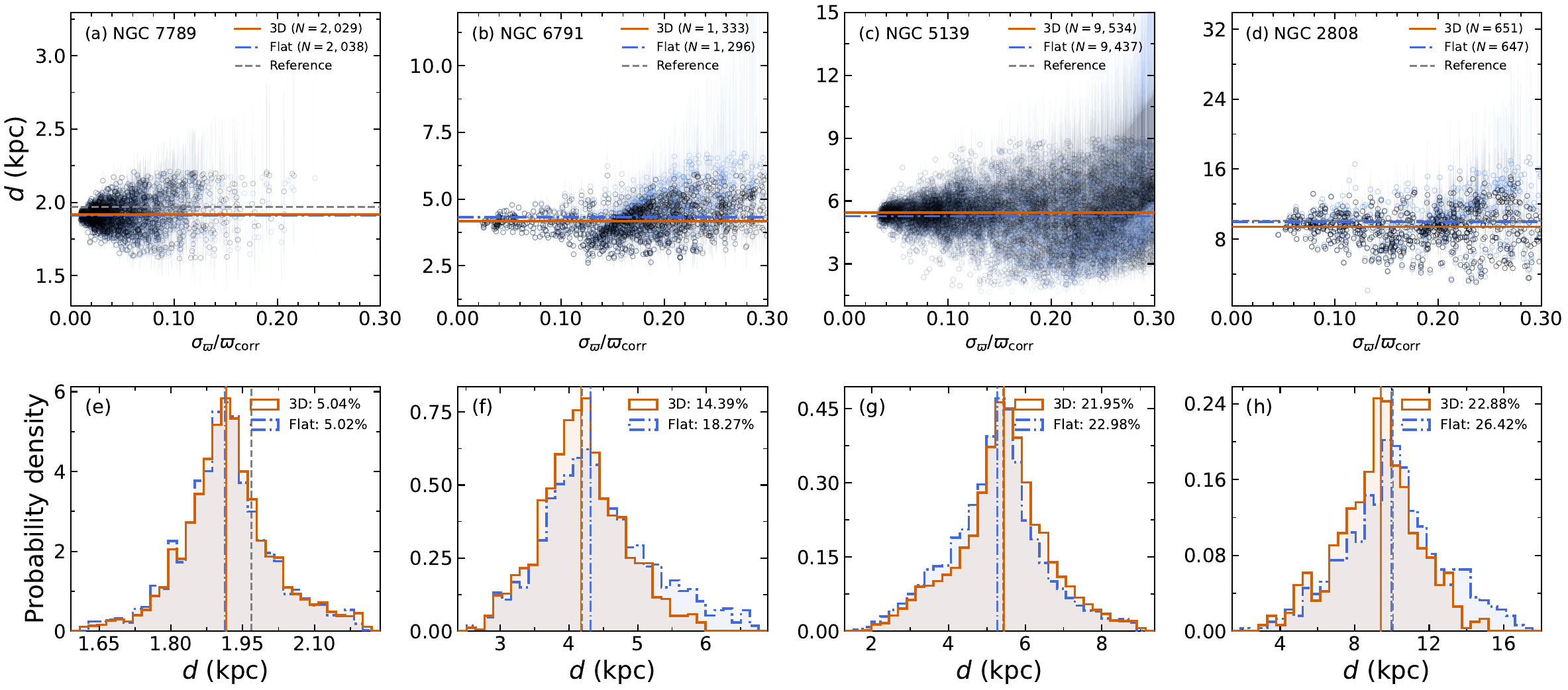}
\caption{Comparison of the 3D and Flat distances for two OCs (NGC~7789 and NGC~6791) and two GCs (NGC~5139 and NGC~2808).
Iterative $3\sigma$ clipping is applied separately to the distance distributions of the two methods.
The upper panels show the distances of individual member stars as a function of relative parallax uncertainty, with error bars indicating the 16th--84th percentile intervals of the distance posteriors.
The numbers of member stars retained after clipping are given in the legends.
The lower panels show the corresponding normalized distance distributions.
The orange solid and blue dash-dotted lines indicate the median distances for the 3D and Flat methods, respectively, while the gray dashed lines mark the reference distances.
The relative distance scatters, defined as the standard deviation divided by the median distance, are given in the lower panels.
}
\label{fig:cluster_validation}
\end{figure*}

\subsection{Validation with Standard Candles}
\label{Sect.4.2}

\par To assess the improvement in distance estimates afforded by the 3D spatial priors, we compare the Flat and 3D distances with independent photometric distances to PRCs and RRLs. Figure~\ref{fig:distance_validation} shows the relative distance residuals for the selected sample of 71,724 PRCs and 27,387 RRLs as a function of relative parallax uncertainty. The relative distance residual (in percent) is defined as
\begin{equation}
\delta_d=100\times\frac{d-d_{\rm ref}}{d_{\rm ref}},
\label{eq:distance_residual}
\end{equation}
where $d_{\rm ref}$ is the reference photometric distance. In each bin of $f_\varpi$, we characterize the residual distribution using its median and robust dispersion, $\sigma=(P_{84}-P_{16})/2$. We perform iterative $3\sigma$ clipping separately for the Flat and 3D distance residuals, using the median and standard deviation at each iteration.

\par For PRCs, the Flat and 3D distances show comparable agreement with the reference distances at $f_\varpi<0.10$. As the parallax precision decreases, the Flat distances become increasingly overestimated, whereas the 3D distances exhibit considerably smaller systematic offsets and dispersions. In the two intervals $0.20\leq f_\varpi<0.25$ and $0.25\leq f_\varpi<0.30$, the median residuals of the Flat distances reach $34.04\%$ and $65.88\%$, respectively, compared with only $4.35\%$ and $11.43\%$ for the 3D distances. The corresponding dispersions are $29.93\%$ and $43.54\%$ for the Flat distances, compared with $19.01\%$ and $19.37\%$ for the 3D distances. Thus, for PRCs with relative parallax uncertainties of $20$--$30\%$, incorporating the 3D spatial priors substantially improves distance accuracy and reduces the scatter by $36$--$56\%$.

\par For RRLs, the median residuals of the 3D distances remain within $\pm3\%$ over the entire range of $f_\varpi$ considered here, whereas the Flat distances are systematically overestimated at $f_\varpi\gtrsim0.25$.
In the intervals $0.20\leq f_\varpi<0.25$ and $0.25\leq f_\varpi<0.30$, the Flat distances exhibit median residuals of 0.82\% and 10.84\%, respectively, compared with 0.38\% and $-1.07\%$ for the 3D distances.
The corresponding dispersions are 27.96\% and 37.03\% for the Flat distances, compared with 24.35\% and 28.94\% for the 3D distances.
Thus, for RRLs with relative parallax uncertainties of 20--30\%, incorporating the 3D spatial priors reduces the systematic distance offsets and decreases the scatter by 13--22\%.


\par The results for both PRCs and RRLs demonstrate the effectiveness of the chemistry-informed spatial priors in improving distance accuracy and precision for the Galactic disk and halo populations, particularly for stars with relative parallax uncertainties of $20$--$30\%$.

\begin{deluxetable}{lrrr}
\tablecaption{Distance Estimates for the Four Selected Star Clusters.
\label{tab:cluster_scatter}}
\setlength{\tabcolsep}{4pt}
\tabletypesize{\footnotesize}
\tablehead{
\colhead{Cluster} &
\colhead{$d_{\rm ref}$} &
\colhead{3D} &
\colhead{Flat} \\
\colhead{} &
\colhead{(kpc)} &
\colhead{(kpc)} &
\colhead{(kpc)}
}
\startdata
NGC 7789 & 1.969 & $1.916\pm0.097$ (5.04\%) & $1.913\pm0.096$ (5.02\%) \\
NGC 6791 & 4.189 & $4.172\pm0.600$ (14.39\%) & $4.316\pm0.789$ (18.27\%) \\
NGC 5139 & 5.430 & $5.448\pm1.196$ (21.95\%) & $5.272\pm1.212$ (22.98\%) \\
NGC 2808 & 10.060 & $9.403\pm2.152$ (22.88\%) & $9.982\pm2.637$ (26.42\%) \\
\enddata
\tablecomments{
For each method, we list the median distance $\widetilde{d}$ and the standard deviation $\sigma_d$ of the member distances in kpc.
The relative distance scatter ($100\times\sigma_d/\widetilde{d}$) is given in parentheses in units of \%.
Iterative $3\sigma$ clipping is applied separately to the distance distributions of the two methods.}
\end{deluxetable}

\subsection{Validation with Star Clusters}
\label{Sect.4.3}

\par Star clusters provide a further test of the internal consistency of our distance estimates, as their members are expected to lie at nearly the same distance. We examine two OCs (NGC~7789 and NGC~6791) and two GCs (NGC~5139 and NGC~2808), spanning a range of reference distances from 1.97 to 10.06~kpc. We apply iterative $3\sigma$ clipping separately to the 3D and Flat distance distributions of each cluster. For each method $m$, we calculate the median distance $d_{{\rm cl},m}$ and the sample standard deviation $s_{{\rm cl},m}$ of the individual member distances. The relative distance offset and scatter (in percent) are defined as
\begin{equation}
\begin{aligned}
\Delta_{{\rm cl},m}&=100\times\frac{d_{{\rm cl},m}-d_{\rm ref}}{d_{\rm ref}},\\
\sigma_{{\rm rel},m}&=100\times\frac{s_{{\rm cl},m}}{d_{{\rm cl},m}},
\end{aligned}
\label{eq:cluster_statistics}
\end{equation}
where $d_{\rm ref}$ is the reference cluster distance adopted from the literature. Note that $\sigma_{{\rm rel},m}$ measures the relative dispersion of individual member distances, rather than the uncertainty in the median cluster distance.

\par Figure~\ref{fig:cluster_validation} shows the individual 3D and Flat distances as a function of relative parallax uncertainty in the upper panels and their corresponding distance distributions in the lower panels. Table~\ref{tab:cluster_scatter} summarizes the median distances, standard deviations, and relative scatters for each cluster. For the nearest cluster, NGC~7789, both methods yield similar median distances and relative scatters of approximately $5\%$. The benefits of incorporating the 3D spatial priors become increasingly apparent for the three more distant clusters.

\par For NGC~6791, the Flat and 3D distances yield relative scatters of $18.27\%$ and $14.39\%$, respectively, with corresponding median offsets of $3.02\%$ and $-0.41\%$. For NGC~5139, the relative scatters are $22.98\%$ for the Flat distances and $21.95\%$ for the 3D distances, with corresponding median offsets of $-2.91\%$ and $0.33\%$. For the most distant cluster, NGC~2808, the 3D distances exhibit a relative scatter of $22.88\%$ and a median offset of $-6.53\%$, compared with $26.42\%$ and $-0.78\%$, respectively, for the Flat distances. When adopting the GC distances from \citet{Harris1996}, the median offsets of the Flat and 3D distances are $1.38\%$ and $4.77\%$ for NGC~5139, and $3.98\%$ and $-2.05\%$ for NGC~2808, respectively, while the relative scatters remain unchanged.
\par Overall, the 3D distances yield $21\%$, $5\%$, and $13\%$ smaller relative scatters than the Flat distances for NGC~6791, NGC~5139, and NGC~2808, respectively. Both the 3D and Flat distances agree well with the GC distances from \citet{Baumgardt2021}, although their relative accuracy depends on the adopted reference distances \citep[e.g.,][]{Harris1996}. The improvement in internal consistency achieved with the 3D spatial priors is independent of this choice. These results provide further evidence that the 3D spatial priors can improve the internal consistency of distance estimates for both the Galactic disk and halo populations.


\begin{deluxetable*}{rllll}
\tablecaption{Distance-related columns of the public \textit{SpecCLIP Gaia DR4 Catalog}.\label{tab:distance_fields}}
\tablehead{
\colhead{No.} &
\colhead{Column name} &
\colhead{Type} &
\colhead{Unit} &
\colhead{Description}
}
\tabletypesize{\footnotesize}
\startdata
27 & \texttt{chem\_pop} & Int8 & --- & Chemical population used to choose the spatial prior$^{b}$ \\
28 & \texttt{d\_3d\_50} & Float32 & pc & Median distance for the population-dependent 3D prior \\
29 & \texttt{d\_3d\_16} & Float32 & pc & 16th percentile of the 3D distance posterior \\
30 & \texttt{d\_3d\_84} & Float32 & pc & 84th percentile of the 3D distance posterior \\
31 & \texttt{d\_3d\_err} & Float32 & pc & Half-width of the 3D posterior interval, $(d_{\rm 3D,84}-d_{\rm 3D,16})/2$ \\
32 & \texttt{d\_3d\_flag} & Int8 & --- & Status of the 3D distance estimate$^{c}$ \\
\noalign{\vskip 1.4pt}
33 & \texttt{d\_flat\_50} & Float32 & pc & Median of the Flat distance posterior \\
34 & \texttt{d\_flat\_16} & Float32 & pc & 16th percentile of the Flat distance posterior \\
35 & \texttt{d\_flat\_84} & Float32 & pc & 84th percentile of the Flat distance posterior \\
36 & \texttt{d\_flat\_err} & Float32 & pc & Half-width of the Flat posterior interval, $(d_{\rm flat,84}-d_{\rm flat,16})/2$ \\
37 & \texttt{flag\_astrometry} & Int8 & --- & Source of parallax, proper motions, and their uncertainties$^{d}$ \\
\enddata
\tablecomments{$^{b}$ Population codes are 0 (unclassified), 1 (low-$\alpha$ disk), 2 (high-$\alpha$ disk), and 3 (halo, [Fe/H] $<-1.2$).\\
$^{c}$ The codes are 0 (success), 1 (posterior boundary warning, estimate retained), and 2 (invalid astrometric inputs, no distance estimate). \\
$^{d}$ Codes 0, 1, 2, and 3 denote \texttt{gaia\_source}, \texttt{JerkColour}, \texttt{OrbitalPoorlyConstrained}, and \texttt{AstroSpectroSB2}, respectively.
}
\end{deluxetable*}
\section{Distance Catalog Description}
\label{Sect.5}

\par Table~\ref{tab:catalogue_summary} summarizes the completeness of our distance catalog. Among the 390,687,276 stars with \texttt{xp\_snr\_mean} $>10$, we obtain Inverse distances for 371,829,414 stars ($95.17\%$) and Bayesian distances for 379,131,156 stars ($97.04\%$) using each of the two priors. Among the 3D distance estimates, 14,565,117 are flagged with a posterior boundary warning.

\par Our distance estimates and associated quantities are released as part of the main \textit{SpecCLIP Gaia DR4 Catalog} (see Table~B1 of Paper~I), with the distance-related columns described in Table~\ref{tab:distance_fields}. For each Bayesian method, we provide the 16th, 50th, and 84th percentiles of the distance posterior, together with the corresponding distance uncertainty, all in pc. We also provide the chemical population assignment used to select the spatial prior and quality flags indicating the status of the 3D distance estimate and the origin of the astrometric measurements. The Inverse distances can be calculated directly from the \textit{Gaia} DR4 parallaxes and \texttt{tentative\_parallax\_bias}, following Section~\ref{Sect.3.1}.

\par For general use, we recommend the 3D distances for stars with \texttt{xp\_snr\_mean} $>10$, \texttt{d\_3d\_flag} $=0$, and \texttt{flag\_astrometry} $=0$ or $1$. These criteria yield a recommended sample of 364,026,465 stars, accounting for $93.18\%$ of all SpecCLIP sources with \texttt{xp\_snr\_mean} $>10$, without imposing any cut on relative parallax uncertainty. For applications requiring reliable distances to individual stars, we further recommend restricting the sample to positive corrected parallaxes with relative uncertainties below $30\%$. Additional cuts on astrometric quality, XP spectral S/N, and relative distance uncertainty (\texttt{d\_3d\_err}/\texttt{d\_3d\_50}) may be applied depending on the scientific application. Particular caution is required when using distances to stars with poorly constrained parallaxes to investigate Galactic structure, as their inferred spatial distributions may largely reflect the adopted spatial priors.

\section{Summary}
\label{Sect.6}

\par In this second paper of the \textit{SpecCLIP Gaia DR4 Catalog} series, we derive Bayesian stellar distances from \textit{Gaia} DR4 parallaxes using two approaches: a flat distance prior and population-dependent 3D Galactic spatial priors informed by SpecCLIP chemical abundances. To improve the catalog completeness, we also recover astrometric measurements for 3,527,560 non-single stars from supplementary \textit{Gaia} DR4 tables.

\par Comparisons among the Inverse, Flat, and 3D distances show that direct parallax inversion is generally sufficient for stars with relative parallax uncertainties below $5\%$. More generally, we identify three regimes of distance inference within the recommended sample. For approximately $58\%$ of the stars, the Flat and 3D distances agree within $5\%$, indicating little sensitivity to the adopted prior. For a further $\sim18\%$, the two estimates differ by at least $5\%$ despite positive corrected parallaxes with relative uncertainties below $30\%$. In this regime, parallaxes still provide meaningful distance constraints, but the choice of spatial prior becomes important. For the remaining $\sim24\%$, the distance estimates are strongly prior-dependent.


\par Comparisons with independent photometric distances to PRCs and RRLs demonstrate that chemistry-informed spatial priors improve distance estimates for both Galactic disk and halo populations.
The improvements are particularly pronounced for stars with relative parallax uncertainties of $20$--$30\%$, for which the 3D spatial priors substantially reduce systematic distance offsets and yield $36$--$56\%$ smaller distance scatters for PRCs and $13$--$22\%$ smaller scatters for RRLs compared with the Flat distances.
Tests using OCs and GCs further confirm the improved internal consistency, with reductions in relative distance scatter of $5$--$21\%$ for the three more distant clusters.


\section*{Acknowledgments}
\par Y.H. acknowledges the support from the National Science Foundation of China (NSFC grant No. 12422303), the Fundamental Research Funds for the Central Universities (grant Nos. 118900M122, E5EQ3301X2, and E4EQ3301X2), and the National Key R\&D Programme of China (grant No. 2019YFA0405503). X.Z. has been supported by a grant from Schmidt Sciences.

\par We acknowledge the use of OpenAI's ChatGPT models for code development, data-analysis assistance, and manuscript editing. All AI-assisted content was reviewed, verified, and further edited by the authors, who take full responsibility for the accuracy and integrity of this work.

\par This work has made use of data from the European Space Agency (ESA) mission \textit{Gaia} (\url{https://www.cosmos.esa.int/gaia}), processed by the \textit{Gaia} Data Processing and Analysis Consortium (DPAC; \url{https://www.cosmos.esa.int/web/gaia/dpac/consortium}). Funding for DPAC has been provided by national institutions, in particular those participating in the \textit{Gaia} Multilateral Agreement.

\bibliography{SpecClip_II_V261216}

@ARTICLE{Astraatmadja2016,
       author = {{Astraatmadja}, Tri L. and {Bailer-Jones}, Coryn A.~L.},
        title = "{Estimating Distances from Parallaxes. II. Performance of Bayesian Distance Estimators on a Gaia-like Catalogue}",
      journal = {\apj},
         year = 2016,
        month = dec,
       volume = {832},
       number = {2},
          eid = {137},
        pages = {137},
          doi = {10.3847/0004-637X/832/2/137},
archivePrefix = {arXiv},
       eprint = {1609.03424},
 primaryClass = {astro-ph.IM},
       adsurl = {https://scixplorer.org/abs/2016ApJ...832..137A}
}

@ARTICLE{BailerJones2015,
       author = {{Bailer-Jones}, Coryn A.~L.},
        title = "{Estimating Distances from Parallaxes}",
      journal = {\pasp},
         year = 2015,
        month = oct,
       volume = {127},
       number = {956},
        pages = {994},
          doi = {10.1086/683116},
archivePrefix = {arXiv},
       eprint = {1507.02105},
 primaryClass = {astro-ph.IM},
       adsurl = {https://scixplorer.org/abs/2015PASP..127..994B}
}

@ARTICLE{BailerJones2018,
       author = {{Bailer-Jones}, C.~A.~L. and {Rybizki}, J. and {Fouesneau}, M. and {Mantelet}, G. and {Andrae}, R.},
        title = "{Estimating Distance from Parallaxes. IV. Distances to 1.33 Billion Stars in Gaia Data Release 2}",
      journal = {\aj},
         year = 2018,
        month = aug,
       volume = {156},
       number = {2},
          eid = {58},
        pages = {58},
          doi = {10.3847/1538-3881/aacb21},
archivePrefix = {arXiv},
       eprint = {1804.10121},
 primaryClass = {astro-ph.SR},
       adsurl = {https://scixplorer.org/abs/2018AJ....156...58B}
}

@ARTICLE{Hasselquist2021,
       author = {{Hasselquist}, Sten and {Hayes}, Christian R. and {Lian}, Jianhui and {Weinberg}, David H. and {Zasowski}, Gail and {Horta}, Danny and {Beaton}, Rachael and {Feuillet}, Diane K. and {Garro}, Elisa R. and {Gallart}, Carme and et al.},
        title = "{APOGEE Chemical Abundance Patterns of the Massive Milky Way Satellites}",
      journal = {\apj},
         year = 2021,
        month = dec,
       volume = {923},
       number = {2},
          eid = {172},
        pages = {172},
          doi = {10.3847/1538-4357/ac25f9},
archivePrefix = {arXiv},
       eprint = {2109.05130},
 primaryClass = {astro-ph.GA},
       adsurl = {https://scixplorer.org/abs/2021ApJ...923..172H}
}

@ARTICLE{BailerJones2021,
       author = {{Bailer-Jones}, C.~A.~L. and {Rybizki}, J. and {Fouesneau}, M. and {Demleitner}, M. and {Andrae}, R.},
        title = "{Estimating Distances from Parallaxes. V. Geometric and Photogeometric Distances to 1.47 Billion Stars in Gaia Early Data Release 3}",
      journal = {\aj},
         year = 2021,
        month = mar,
       volume = {161},
       number = {3},
          eid = {147},
        pages = {147},
          doi = {10.3847/1538-3881/abd806},
archivePrefix = {arXiv},
       eprint = {2012.05220},
 primaryClass = {astro-ph.SR},
       adsurl = {https://scixplorer.org/abs/2021AJ....161..147B}
}

@ARTICLE{Carollo2010,
       author = {{Carollo}, Daniela and {Beers}, Timothy C. and {Chiba}, Masashi and {Norris}, John E. and {Freeman}, Ken C. and {Lee}, Young Sun and {Ivezi{\'c}}, {\v{Z}}eljko and {Rockosi}, Constance M. and {Yanny}, Brian},
        title = "{Structure and Kinematics of the Stellar Halos and Thick Disks of the Milky Way Based on Calibration Stars from Sloan Digital Sky Survey DR7}",
      journal = {\apj},
         year = 2010,
        month = mar,
       volume = {712},
       number = {1},
        pages = {692-727},
          doi = {10.1088/0004-637X/712/1/692},
archivePrefix = {arXiv},
       eprint = {0909.3019},
 primaryClass = {astro-ph.GA},
       adsurl = {https://scixplorer.org/abs/2010ApJ...712..692C}
}

@ARTICLE{Gaia2016,
       author = {{Gaia Collaboration} and {Prusti}, T. and {de Bruijne}, J.~H.~J. and {Brown}, A.~G.~A. and {Vallenari}, A. and {Babusiaux}, C. and {Bailer-Jones}, C.~A.~L. and {Bastian}, U. and {Biermann}, M. and {Evans}, D.~W. and et al.},
        title = "{The Gaia mission}",
      journal = {\aap},
         year = 2016,
        month = nov,
       volume = {595},
          eid = {A1},
        pages = {A1},
          doi = {10.1051/0004-6361/201629272},
archivePrefix = {arXiv},
       eprint = {1609.04153},
 primaryClass = {astro-ph.IM},
       adsurl = {https://scixplorer.org/abs/2016A&A...595A...1G}
}

@ARTICLE{Huang2020,
       author = {{Huang}, Yang and {Sch{\"o}nrich}, Ralph and {Zhang}, Huawei and {Wu}, Yaqian and {Chen}, Bingqiu and {Wang}, Haifeng and {Xiang}, Maosheng and {Wang}, Chun and {Yuan}, Haibo and {Li}, Xinyi and et al.},
        title = "{Mapping the Galactic Disk with the LAMOST and Gaia Red Clump Sample. I. Precise Distances, Masses, Ages, and 3D Velocities of {\ensuremath{\sim}}140,000 Red Clump Stars}",
      journal = {\apjs},
         year = 2020,
        month = aug,
       volume = {249},
       number = {2},
          eid = {29},
        pages = {29},
          doi = {10.3847/1538-4365/ab994f},
archivePrefix = {arXiv},
       eprint = {2006.02686},
 primaryClass = {astro-ph.SR},
       adsurl = {https://scixplorer.org/abs/2020ApJS..249...29H}
}

@ARTICLE{McMillan2018,
       author = {{McMillan}, Paul J. and {Kordopatis}, Georges and {Kunder}, Andrea and {Binney}, James and {Wojno}, Jennifer and {Zwitter}, Toma{\v{z}} and {Steinmetz}, Matthias and {Bland-Hawthorn}, Joss and {Gibson}, Brad K. and {Gilmore}, Gerard and et al.},
        title = "{Improved distances and ages for stars common to TGAS and RAVE}",
      journal = {\mnras},
         year = 2018,
        month = jul,
       volume = {477},
       number = {4},
        pages = {5279-5300},
          doi = {10.1093/mnras/sty990},
archivePrefix = {arXiv},
       eprint = {1707.04554},
 primaryClass = {astro-ph.GA},
       adsurl = {https://scixplorer.org/abs/2018MNRAS.477.5279M}
}

@ARTICLE{Juric2008,
       author = {{Juri{\'c}}, Mario and {Ivezi{\'c}}, {\v{Z}}eljko and {Brooks}, Alyson and {Lupton}, Robert H. and {Schlegel}, David and {Finkbeiner}, Douglas and {Padmanabhan}, Nikhil and {Bond}, Nicholas and {Sesar}, Branimir and {Rockosi}, Constance M. and et al.},
        title = "{The Milky Way Tomography with SDSS. I. Stellar Number Density Distribution}",
      journal = {\apj},
         year = 2008,
        month = feb,
       volume = {673},
       number = {2},
        pages = {864-914},
          doi = {10.1086/523619},
archivePrefix = {arXiv},
       eprint = {astro-ph/0510520},
 primaryClass = {astro-ph},
       adsurl = {https://scixplorer.org/abs/2008ApJ...673..864J}
}

@ARTICLE{Vasiliev2021,
       author = {{Vasiliev}, Eugene and {Baumgardt}, Holger},
        title = "{Gaia EDR3 view on galactic globular clusters}",
      journal = {\mnras},
         year = 2021,
        month = aug,
       volume = {505},
       number = {4},
        pages = {5978-6002},
          doi = {10.1093/mnras/stab1475},
archivePrefix = {arXiv},
       eprint = {2102.09568},
 primaryClass = {astro-ph.GA},
       adsurl = {https://scixplorer.org/abs/2021MNRAS.505.5978V}
}

@ARTICLE{Baumgardt2021,
       author = {{Baumgardt}, H. and {Vasiliev}, E.},
        title = "{Accurate distances to Galactic globular clusters through a combination of Gaia EDR3, HST, and literature data}",
      journal = {\mnras},
         year = 2021,
        month = aug,
       volume = {505},
       number = {4},
        pages = {5957-5977},
          doi = {10.1093/mnras/stab1474},
archivePrefix = {arXiv},
       eprint = {2105.09526},
 primaryClass = {astro-ph.GA},
       adsurl = {https://ui.adsabs.harvard.edu/abs/2021MNRAS.505.5957B}
}

@ARTICLE{Li2023,
       author = {{Li}, Xin-Yi and {Huang}, Yang and {Liu}, Gao-Chao and {Beers}, Timothy C. and {Zhang}, Hua-Wei},
        title = "{Photometric Metallicity and Distance Estimates for 136,000 RR Lyrae Stars from Gaia Data Release 3}",
      journal = {\apj},
         year = 2023,
        month = feb,
       volume = {944},
       number = {1},
          eid = {88},
        pages = {88},
          doi = {10.3847/1538-4357/acadd5},
archivePrefix = {arXiv},
       eprint = {2206.07668},
 primaryClass = {astro-ph.SR},
       adsurl = {https://scixplorer.org/abs/2023ApJ...944...88L}
}

@ARTICLE{Hunt2024,
       author = {{Hunt}, Emily L. and {Reffert}, Sabine},
        title = "{Improving the open cluster census. III. Using cluster masses, radii, and dynamics to create a cleaned open cluster catalogue}",
      journal = {\aap},
         year = 2024,
        month = jun,
       volume = {686},
          eid = {A42},
        pages = {A42},
          doi = {10.1051/0004-6361/202348662},
archivePrefix = {arXiv},
       eprint = {2403.05143},
 primaryClass = {astro-ph.GA},
       adsurl = {https://scixplorer.org/abs/2024A&A...686A..42H}
}

@ARTICLE{RixBovy2013,
       author = {{Rix}, Hans-Walter and {Bovy}, Jo},
        title = "{The Milky Way's stellar disk. Mapping and modeling the Galactic disk}",
      journal = {\aapr},
         year = 2013,
        month = may,
       volume = {21},
          eid = {61},
        pages = {61},
          doi = {10.1007/s00159-013-0061-8},
archivePrefix = {arXiv},
       eprint = {1301.3168},
 primaryClass = {astro-ph.GA},
       adsurl = {https://scixplorer.org/abs/2013A&ARv..21...61R}
}

@ARTICLE{Gaia2018,
       author = {{Gaia Collaboration} and {Brown}, A.~G.~A. and {Vallenari}, A. and {Prusti}, T. and {de Bruijne}, J.~H.~J. and {Babusiaux}, C. and {Bailer-Jones}, C.~A.~L. and {Biermann}, M. and {Evans}, D.~W. and {Eyer}, L. and et al.},
        title = "{Gaia Data Release 2. Summary of the contents and survey properties}",
      journal = {\aap},
         year = 2018,
        month = aug,
       volume = {616},
          eid = {A1},
        pages = {A1},
          doi = {10.1051/0004-6361/201833051},
archivePrefix = {arXiv},
       eprint = {1804.09365},
 primaryClass = {astro-ph.GA},
       adsurl = {https://scixplorer.org/abs/2018A&A...616A...1G}
}

@ARTICLE{Gaia2021,
       author = {{Gaia Collaboration} and {Brown}, A.~G.~A. and {Vallenari}, A. and {Prusti}, T. and {de Bruijne}, J.~H.~J. and {Babusiaux}, C. and {Biermann}, M. and {Creevey}, O.~L. and {Evans}, D.~W. and {Eyer}, L. and et al.},
        title = "{Gaia Early Data Release 3. Summary of the contents and survey properties}",
      journal = {\aap},
         year = 2021,
        month = may,
       volume = {649},
          eid = {A1},
        pages = {A1},
          doi = {10.1051/0004-6361/202039657},
archivePrefix = {arXiv},
       eprint = {2012.01533},
 primaryClass = {astro-ph.GA},
       adsurl = {https://scixplorer.org/abs/2021A&A...649A...1G}
}

@ARTICLE{Luri2018,
       author = {{Luri}, X. and {Brown}, A.~G.~A. and {Sarro}, L.~M. and {Arenou}, F. and {Bailer-Jones}, C.~A.~L. and {Castro-Ginard}, A. and {de Bruijne}, J. and {Prusti}, T. and {Babusiaux}, C. and {Delgado}, H.~E.},
        title = "{Gaia Data Release 2. Using Gaia parallaxes}",
      journal = {\aap},
         year = 2018,
        month = aug,
       volume = {616},
          eid = {A9},
        pages = {A9},
          doi = {10.1051/0004-6361/201832964},
archivePrefix = {arXiv},
       eprint = {1804.09376},
 primaryClass = {astro-ph.IM},
       adsurl = {https://scixplorer.org/abs/2018A&A...616A...9L}
}

@ARTICLE{Anders2019,
       author = {{Anders}, F. and {Khalatyan}, A. and {Chiappini}, C. and {Queiroz}, A.~B. and {Santiago}, B.~X. and {Jordi}, C. and {Girardi}, L. and {Brown}, A.~G.~A. and {Matijevi{\v{c}}}, G. and {Monari}, G. and et al.},
        title = "{Photo-astrometric distances, extinctions, and astrophysical parameters for Gaia DR2 stars brighter than G = 18}",
      journal = {\aap},
         year = 2019,
        month = aug,
       volume = {628},
          eid = {A94},
        pages = {A94},
          doi = {10.1051/0004-6361/201935765},
archivePrefix = {arXiv},
       eprint = {1904.11302},
 primaryClass = {astro-ph.GA},
       adsurl = {https://scixplorer.org/abs/2019A&A...628A..94A}
}

@ARTICLE{Anders2022,
       author = {{Anders}, F. and {Khalatyan}, A. and {Queiroz}, A.~B.~A. and {Chiappini}, C. and {Ard{\`e}vol}, J. and {Casamiquela}, L. and {Figueras}, F. and {Jim{\'e}nez-Arranz}, {\'O}. and {Jordi}, C. and {Mongui{\'o}}, M. and et al.},
        title = "{Photo-astrometric distances, extinctions, and astrophysical parameters for Gaia EDR3 stars brighter than G = 18.5}",
      journal = {\aap},
         year = 2022,
        month = feb,
       volume = {658},
          eid = {A91},
        pages = {A91},
          doi = {10.1051/0004-6361/202142369},
archivePrefix = {arXiv},
       eprint = {2111.01860},
 primaryClass = {astro-ph.GA},
       adsurl = {https://scixplorer.org/abs/2022A&A...658A..91A}
}

@ARTICLE{LeungBovy2019,
       author = {{Leung}, Henry W. and {Bovy}, Jo},
        title = "{Simultaneous calibration of spectro-photometric distances and the Gaia DR2 parallax zero-point offset with deep learning}",
      journal = {\mnras},
         year = 2019,
        month = oct,
       volume = {489},
       number = {2},
        pages = {2079-2096},
          doi = {10.1093/mnras/stz2245},
archivePrefix = {arXiv},
       eprint = {1902.08634},
 primaryClass = {astro-ph.GA},
       adsurl = {https://scixplorer.org/abs/2019MNRAS.489.2079L}
}

@ARTICLE{Andrae2023,
       author = {{Andrae}, Ren{\'e} and {Rix}, Hans-Walter and {Chandra}, Vedant},
        title = "{Robust Data-driven Metallicities for 175 Million Stars from Gaia XP Spectra}",
      journal = {\apjs},
         year = 2023,
        month = jul,
       volume = {267},
       number = {1},
          eid = {8},
        pages = {8},
          doi = {10.3847/1538-4365/acd53e},
archivePrefix = {arXiv},
       eprint = {2302.02611},
 primaryClass = {astro-ph.SR},
       adsurl = {https://scixplorer.org/abs/2023ApJS..267....8A}
}

@ARTICLE{Zhang2023,
       author = {{Zhang}, Xiangyu and {Green}, Gregory M. and {Rix}, Hans-Walter},
        title = "{Parameters of 220 million stars from Gaia BP/RP spectra}",
      journal = {\mnras},
         year = 2023,
        month = sep,
       volume = {524},
       number = {2},
        pages = {1855-1884},
          doi = {10.1093/mnras/stad1941},
archivePrefix = {arXiv},
       eprint = {2303.03420},
 primaryClass = {astro-ph.SR},
       adsurl = {https://scixplorer.org/abs/2023MNRAS.524.1855Z}
}

@ARTICLE{BlandHawthorn2016,
       author = {{Bland-Hawthorn}, Joss and {Gerhard}, Ortwin},
        title = "{The Galaxy in Context: Structural, Kinematic, and Integrated Properties}",
      journal = {\araa},
         year = 2016,
        month = sep,
       volume = {54},
        pages = {529-596},
          doi = {10.1146/annurev-astro-081915-023441},
archivePrefix = {arXiv},
       eprint = {1602.07702},
 primaryClass = {astro-ph.GA},
       adsurl = {https://scixplorer.org/abs/2016ARA&A..54..529B}
}

@ARTICLE{GravityCollaboration2024,
       author = {{Gravity Collaboration} and {Abd El Dayem}, K. and {Abuter}, R. and {Aimar}, N. and {Amaro Seoane}, P. and {Amorim}, A. and {Beck}, J. and {Berger}, J.~P. and {Bonnet}, H. and {Bourdarot}, G. and et al.},
        title = "{Improving constraints on the extended mass distribution in the Galactic center with stellar orbits}",
      journal = {\aap},
         year = 2024,
        month = dec,
       volume = {692},
          eid = {A242},
        pages = {A242},
          doi = {10.1051/0004-6361/202452274},
archivePrefix = {arXiv},
       eprint = {2409.12261},
 primaryClass = {astro-ph.GA},
       adsurl = {https://scixplorer.org/abs/2024A&A...692A.242G}
}

@ARTICLE{Zhao2026,
       author = {{Zhao}, Xiaosheng and {Huang}, Yang and {Xue}, Guirong and {Kong}, Xiao and {Liu}, Jifeng and {Tang}, Xiaoyu and {Beers}, Timothy C. and {Ting}, Yuan-Sen and {Luo}, A.-Li},
        title = "{SpecCLIP: Aligning and Translating Spectroscopic Measurements for Stars}",
      journal = {\apj},
         year = 2026,
        month = feb,
       volume = {998},
       number = {2},
          eid = {189},
        pages = {189},
          doi = {10.3847/1538-4357/ae2c7e},
archivePrefix = {arXiv},
       eprint = {2507.01939},
 primaryClass = {astro-ph.IM},
       adsurl = {https://scixplorer.org/abs/2026ApJ...998..189Z}
}

@ARTICLE{Creevey2026,
       author = {{Creevey}, O.~L. and {Andrae}, R. and {Baudeau}, N. and {Bellas-Velidis}, I. and {Delchambre}, L. and {Drimmel}, R. and {Fouesneau}, M. and {Fr{\'e}mat}, Y. and {Garabato}, D. and {Hatzidimitriou}, D. and et al.},
        title = "{Gaia Data Release 4: The astrophysical parameters}",
      journal = {arXiv e-prints},
         year = 2026,
        month = dec,
          eid = {arXiv:2612.04802},
        pages = {arXiv:2612.04802},
          doi = {10.48550/arXiv.2612.04802},
archivePrefix = {arXiv},
       eprint = {2612.04802},
 primaryClass = {astro-ph.GA},
       adsurl = {https://scixplorer.org/abs/2026arXiv261204802C}
}

@ARTICLE{Arenou2026,
       author = {{Arenou}, F. and {Panuzzo}, P. and {Leclerc}, N. and {Halbwachs}, J.-L. and {Faes}, S. and {Roux}, W. and {Bastian}, U. and {Gavras}, P. and {Steidelm{\"u}ller}, H. and {Klioner}, S. and et al.},
        title = "{Gaia DR4: Astrometric Binary Processing}",
      journal = {arXiv e-prints},
         year = 2026,
        month = dec,
          eid = {arXiv:2612.04623},
        pages = {arXiv:2612.04623},
          doi = {10.48550/arXiv.2612.04623},
archivePrefix = {arXiv},
       eprint = {2612.04623},
 primaryClass = {astro-ph.SR},
       adsurl = {https://scixplorer.org/abs/2026arXiv261204623A}
}

@article{Lindegren2026,
 title={{Gaia Data Release 4. A tentative recipe for the parallax bias versus magnitude, colour, and position}},
 author={Lindegren, L. and Torra, F. and Ramos-Lerate, M. and others},
 journal={\aap}, year={2026}, doi={10.1051/0004-6361/202661211}
}

@ARTICLE{Huang2021,
       author = {{Huang}, Yang and {Yuan}, Haibo and {Beers}, Timothy C. and {Zhang}, Huawei},
        title = "{The Parallax Zero-point of Gaia Early Data Release 3 from LAMOST Primary Red Clump Stars}",
      journal = {\apjl},
         year = 2021,
        month = mar,
       volume = {910},
       number = {1},
          eid = {L5},
        pages = {L5},
          doi = {10.3847/2041-8213/abe69a},
archivePrefix = {arXiv},
       eprint = {2101.09691},
 primaryClass = {astro-ph.GA},
       adsurl = {https://scixplorer.org/abs/2021ApJ...910L...5H}
}

@ARTICLE{Clementini2026,
       author = {{Clementini}, G. and {Garofalo}, A. and {Molinaro}, R. and {Ripepi}, V. and {Leccia}, S. and {Monti}, L. and {Muraveva}, T. and {Sartoretti}, P. and {Marconi}, M. and {Szabados}, L. and et al.},
        title = "{Gaia Data Release 4: Specific processing and validation of all-sky RR Lyrae and Cepheid stars - The RR Lyrae sample}",
      journal = {arXiv e-prints},
         year = 2026,
        month = dec,
          eid = {arXiv:2612.03525},
        pages = {arXiv:2612.03525},
          doi = {10.48550/arXiv.2612.03525},
archivePrefix = {arXiv},
       eprint = {2612.03525},
 primaryClass = {astro-ph.SR},
       adsurl = {https://scixplorer.org/abs/2026arXiv261203525C}
}

@ARTICLE{Navarro2011,
       author = {{Navarro}, Julio F. and {Abadi}, Mario G. and {Venn}, Kim A. and {Freeman}, K.~C. and {Anguiano}, Borja},
        title = "{Through thick and thin: kinematic and chemical components in the solar neighbourhood}",
      journal = {\mnras},
         year = 2011,
        month = apr,
       volume = {412},
       number = {2},
        pages = {1203-1209},
          doi = {10.1111/j.1365-2966.2010.17975.x},
archivePrefix = {arXiv},
       eprint = {1009.0020},
 primaryClass = {astro-ph.GA},
       adsurl = {https://scixplorer.org/abs/2011MNRAS.412.1203N}
}

@ARTICLE{Hayden2015,
       author = {{Hayden}, Michael R. and {Bovy}, Jo and {Holtzman}, Jon A. and {Nidever}, David L. and {Bird}, Jonathan C. and {Weinberg}, David H. and {Andrews}, Brett H. and {Majewski}, Steven R. and {Allende Prieto}, Carlos and {Anders}, Friedrich and et al.},
        title = "{Chemical Cartography with APOGEE: Metallicity Distribution Functions and the Chemical Structure of the Milky Way Disk}",
      journal = {\apj},
         year = 2015,
        month = aug,
       volume = {808},
       number = {2},
          eid = {132},
        pages = {132},
          doi = {10.1088/0004-637X/808/2/132},
archivePrefix = {arXiv},
       eprint = {1503.02110},
 primaryClass = {astro-ph.GA},
       adsurl = {https://scixplorer.org/abs/2015ApJ...808..132H}
}

@ARTICLE{Harris1996,
       author = {{Harris}, William E.},
        title = "{A Catalog of Parameters for Globular Clusters in the Milky Way}",
      journal = {\aj},
         year = 1996,
        month = oct,
       volume = {112},
        pages = {1487},
          doi = {10.1086/118116},
       adsurl = {https://scixplorer.org/abs/1996AJ....112.1487H}
}

@ARTICLE{Yan2019,
       author = {{Yan}, Yepeng and {Du}, Cuihua and {Liu}, Shuai and {Li}, Hefan and {Shi}, Jianrong and {Chen}, Yuqin and {Ma}, Jun and {Wu}, Zhenyu},
        title = "{Chemical and Kinematic Properties of the Galactic Disk from the LAMOST and Gaia Sample Stars}",
      journal = {\apj},
         year = 2019,
        month = jul,
       volume = {880},
       number = {1},
          eid = {36},
        pages = {36},
          doi = {10.3847/1538-4357/ab287d},
archivePrefix = {arXiv},
       eprint = {1906.03875},
 primaryClass = {astro-ph.GA},
       adsurl = {https://scixplorer.org/abs/2019ApJ...880...36Y}
}
\bibliographystyle{aasjournal}
\end{document}